%% file: Breakdown_paper_minipic.tex
\documentclass[%
 aip,
 amsmath,amssymb,
]{revtex4-1}

\input{customed_settings_pop}

\makeatletter
\def\@email#1#2{%
 \endgroup
 \patchcmd{\titleblock@produce}
  {\frontmatter@RRAPformat}
  {\frontmatter@RRAPformat{\produce@RRAP{*#1\href{mailto:#2}{#2}}}\frontmatter@RRAPformat}
  {}{}
}%
\makeatother
\begin{document}

\preprint{AIP/123-QED}

\title[\parbox{\linewidth}{Role of sidewall secondary electron emission in narrow-gap gas breakdown: Calibrating yields with Bayesian optimization}]{Role of sidewall secondary electron emission in narrow-gap gas breakdown: Calibrating yields with Bayesian optimization}
\author{W. Villafana}
 \email{wvillafa@umich.edu}
 \affiliation{Princeton Plasma Physics Laboratory, Princeton NJ 08543 USA}
 \affiliation{Now at Department of Electrical Engineering and Computer Science, University of Michigan, Ann Arbor, Michigan 48109-2122, USA}
\author{S.~Sarwar}%
\affiliation{Princeton Plasma Physics Laboratory, Princeton NJ 08543 USA}
\author{A.~T.~Powis}%
\affiliation{Princeton Plasma Physics Laboratory, Princeton NJ 08543 USA}
\author{I.~D.~Kaganovich}%
\affiliation{Princeton Plasma Physics Laboratory, Princeton NJ 08543 USA}
\author{A.~V.~Khrabrov}
\affiliation{Princeton Plasma Physics Laboratory, Princeton NJ 08543 USA}

\date{\today}

\begin{abstract}
Gas breakdown in a narrow gap typical of plasma processing chambers is investigated numerically using test particles and 2D3V particle-in-cell simulations.
Although electron wall losses are known to increase the breakdown voltage, electron-induced secondary electron emission shifts the Paschen curve for very narrow gaps downward due to the effects of strong secondary electron emission by replenishing the population of high-energy electrons driving the ionization. 
On the left branch, at $pL\sim\SI{0.1}{\torr\centi\meter}$, true secondary electrons make the largest contribution to this replenishment, while on the right branch, where $pL$ is a few times $\SI{1}{\torr\centi\meter}$, the contribution of elastically reflected electrons dominates.
Secondary electron yield parameters are inferred from breakdown voltage measurements by combining Bayesian optimization with test particle simulations governed by physics-based constraints.
Using 2D3V particle-in-cell simulations to calibrate secondary electron yields directly would take so many costly runs that the approach is computationally impractical. 
The proposed method produces physically consistent yield data at a fraction of that cost.
\end{abstract}

\maketitle

\section{Introduction}

Low-temperature plasmas are commonly used in the semiconductor industry to etch, deposit, or modify the surfaces of wafers, which—once processed—become the fundamental building blocks of microchips\citep{raufModelingPlasmaProcessing2023}.
To meet the growing demand for computational power, the size of transistor features has steadily decreased~\citep{theisNewBeginningInformation,donnellyPlasmaEtchingYesterday2013}.
However, as miniaturization faces growing challenges~\citep{adamovich2022PlasmaRoadmap2022,theisNewBeginningInformation}, more intricate 3D structures are required, such as high-aspect-ratio trenches~\citep{huangPlasmaEtchingHigh2019,donnellyPlasmaEtchingYesterday2013}.
High aspect ratio etching can be achieved using complex waveforms, in which the bias voltage can vary by several hundreds of volts~\citep{lafleurTailoredwaveformExcitationCapacitively2015,economouPulsedPlasmaEtching2014} over a period.
The presence of high voltages makes typical capacitive-coupled plasma reactors (CCP) or inductively coupled plasma reactors (ICP) prone to undesirable breakdowns, particularly when narrow gap holes, used for showerheads or wafer lift pin holes for example, are present in the reactor.
Unfortunately, such narrow gaps are quite common in both ICP and CCP reactors\citep{babaevaPenetrationPlasmaWaferfocus2007,parkMicrorangeUniformityControl2021}.
In a recent study, Son \textit{et al.} \citep{sonUnintendedGasBreakdowns2023} demonstrated that showerhead geometries could be vulnerable to breakdowns, which can damage the gas distribution system and contaminate the ICP reactor. 
The breakdown voltage in the showerhead was found to decrease when plasma from the ICP reactor leaked into the gap.
Furthermore, once a breakdown occurred, the reactor became more prone to subsequent breakdown events.

In the classic Townsend theory, the breakdown voltage is given by the Paschen curve $V_B=f(pL)$, where the breakdown voltage $V_B$ depends on the product of the distance between the electrodes, $L$, and the pressure of the gas, $p$.
This breakdown criterion can be derived analytically using the particle balance between the exponential multiplication of electrons and their losses due to recombination and wall absorption. 
However, the standard Paschen law holds for only a moderate range of $pd$ values, a simple two-plate geometry, a uniform Direct Current (DC) voltage drop and certain gases. 
In more complex configurations such as non-planar electrodes, applied magnetic fields, or Radio-Frequency voltages~\citep{lisovskiyRfBreakdownLowpressure1998}, the Paschen law is significantly modified\cite{kimReviewGasBreakdown2022}.
In a cylindrical tube geometry, electrons diffuse radially to the side wall, increasing the voltage drop needed to trigger a gas breakdown.
 Kolobov and Fiala~\citep{kolobovTransitionTownsendDischarge1994} derived a 2D radial-axial fluid model of ions and electrons under perfect Townsend breakdown conditions in a uniform neutral gas background in a tube of radius $R$.
In the resulting analytical breakdown criterion, the first Townsend coefficient $\alpha$ is effectively reduced by electron wall losses and becomes $\alpha-D/(\mu E)(J_{0,0}/R)$, where $D$ is the electron diffusion coefficient perpendicular to the applied electric field $E$, $\mu$ is the electron mobility coefficient and $J_{0,0}=2.4$ the first root of the zeroth-order Bessel function $J_0$.
Following up on this work, Lisovskiy \textit{et al.}~\citep{lisovskiyLowpressureGasBreakdown2000,lisovskiyDcBreakdownLow2011} conducted experiments on tubes of various lengths and radii and found that wall effects were significant when the ratio $L/R$ is large,  meaning the tube is elongated. 
In long tubes, when $L/R\gg1$, the breakdown condition can be replaced by a particle balance where ionization, driven by the imposed electric field, must compensate wall losses due to diffusion. 
Lisovskiy \textit{et al.}~\citep{lisovskiyElectricFieldNonuniformity2017a,lisovskiyModelingGasBreakdown2022} later observed that the disk-shaped electrodes, sitting at both ends of the tubes, could generate a non-uniform electric field in their vicinity due to their finite size.
At a high-pressure regime, corresponding to the right branch of the Paschen curve, an enhanced electric field near the electrodes globally increases charged particle production, and the breakdown voltage is lowered. 
In contrast, at lower pressures, for the left branch of the Paschen curve, the electric field non-uniformity reduces the field strength in most of the tube for a given potential drop.
The ionization production is globally less efficient in this regime, and the breakdown voltage must increase. 
Wall charging~\citep{altrichter1974}, that may arise during pre-breakdown conditions, can also generate a radial electric field, thus enhancing electron wall losses, which increases the breakdown voltage.
However, Lisovskiy \textit{et al.}~\citep{lisovskiyElectricFieldNonuniformity2017a} point out that a comprehensive description of this phenomenon requires accounting for secondary electron emission (SEE) processes. 

The present paper differs from previously established work on breakdown occurring in cylindrical gaps~\citep{kolobovTransitionTownsendDischarge1994,lisovskiyLowpressureGasBreakdown2000,lisovskiyDcBreakdownLow2011,lisovskiyElectricFieldNonuniformity2017a,lisovskiyModelingGasBreakdown2022}.
Indeed, narrow gap holes in a plasma source, such as in a showerhead geometry, exhibit a non-uniform neutral pressure, which significantly modifies the first Townsend coefficient and charged particles' motion. 
Besides, electron-induced SEE can strongly affect the breakdown process in long tubes~\citep{sonUnintendedGasBreakdowns2023,lisovskiyElectricFieldNonuniformity2017a} akin to multipactor effect in microwave breakdown or surface discharges~\citep{kishekMultipactorDischargeMetals1998,liuFlashSimNovelParticleincell2025,iqbalRecentAdvancesMultipactor2023}, but studying its effect remains challenging.
Indeed, modeling SEE remains uncertain because exact probabilities of SEE involve three populations of SEE electrons (true secondaries, inelastically back-scattered, and elastically back-scattered electrons) that originate from the wall following the impact of an incident electron are function of wall conditions and may change during the discharge and also depend on previous history, i.e., the number of previous breakdowns.
 
Existing SEE yield (SEEY) models~\citep{dunaevskySecondaryElectronEmission2003,barralWallMaterialEffects2003,ludwickNewFitSecondary2018,vaughanNewFormulaSecondary1989,furmanProbabilisticModelSimulation2002} involve anywhere from a few to tens of parameters, reflecting a trade-off between simplicity and accuracy. 
Simplified models can miss key physics; for instance, Horváth \textit{et al.}~\citep{horvathRoleElectronInduced2017} showed that energy-dependent electron-induced SEE can increase plasma density fivefold compared to constant coefficients. 
However, these parameters must be tuned for each material and may have large uncertainties.
In addition, measuring SEE yields at low energy ($<10-\SI{20}{\electronvolt}$) is challenging~\citep{andronovSecondaryElectronEmission2013,andronovSecondaryElectronEmission2014} and consequently the available experimental data are scarce. 
Therefore, assessing the accuracy of SEE models at low energy for different materials remains difficult.

The SEE yields can either be calibrated or verified by solving an inverse problem: determine the SEEY for a given voltage breakdown data with numerical simulations combined with experiments, that is, using experimental data for voltage breakdown for the conditions where breakdown strongly depends on SEE yields.
Schulenberg \textit{et al.}~\citep{schulenbergMultidiagnosticExperimentalValidation2021a} measured plasma density, ion flux–energy distribution, and spatio-temporal electron-impact excitation rate using Langmuir probes, a retarding field energy analyzer, and phase-resolved optical emission spectroscopy, respectively.
By comparing these measurements with 1D3V PIC/MCC simulations, they determined the ion-induced SEE coefficient and the electron-induced elastic yield.
In follow-up papers, Masheyeva \textit{et al.}~\citep{masheyevaInsituDeterminationEffective2025,masheyevaInsituDeterminationEffective2026} proposed an alternative method to determine the effective ion-induced SEE coefficient, which requires only a measurement of DC self-bias for comparison with 1D3V PIC/MCC simulations of a dual-frequency CCP.
By avoiding optical diagnostics, this technique makes the estimation of SEE yields more practical.
However, systematic comparison of numerical simulations against experiments can become tedious and prohibitive if too many parameters require tuning.
One solution is to use a Bayesian optimization technique to efficiently explore the search parameter space~\citep{snoekPracticalBayesianOptimization,shahriariTakingHumanOut2016,frazierBayesianOptimization2018,brochuTutorialBayesianOptimization} and hence reduce the number of iterations to reach convergence.
In \refonlinecite{dingMachineLearningBased2021}, this strategy was applied to determine five to six unknown coefficients of a forced Helmholtz–Duffing oscillator, an ordinary differential equation, governing the motion of a levitated dust grain in a plasma sheath.
However, that model is inexpensive to evaluate, whereas kinetic simulations, which are required in the present work, restrict the search to a limited number of evaluations.

In the present paper, we conduct a follow-up numerical study based on our previous experimental study of the breakdown in the narrow gap \refonlinecite{sonUnintendedGasBreakdowns2023} to assess the role of electron-induced SEE on the Paschen curve for narrow gap geometry relevant in plasma processing chambers and more ambitiously to estimate parameters of SEEY based on the voltage breakdown data.
\Cref{section_1_methodology} details our calibration strategy, which couples Bayesian optimization to test-particle simulations. 
\Cref{section_2_results} evaluates the optimizer's performance and analyzes the effect of sidewall SEE on the Paschen curve and the electron kinetics, including a sensitivity analysis.
\Cref{section_3_2d_pic} validates the calibrated parameters with 2D3V particle-in-cell simulations. 
Conclusions are given in \Cref{section_conclusion}.

\section{Methodology}
\label{section_1_methodology}

\subsection{Experimental setup and main modeling assumption}
\label{sec_1_subsec_1_experiment_main_assumption}

\begin{figure}[!htb] 
	\centering
	\includegraphics{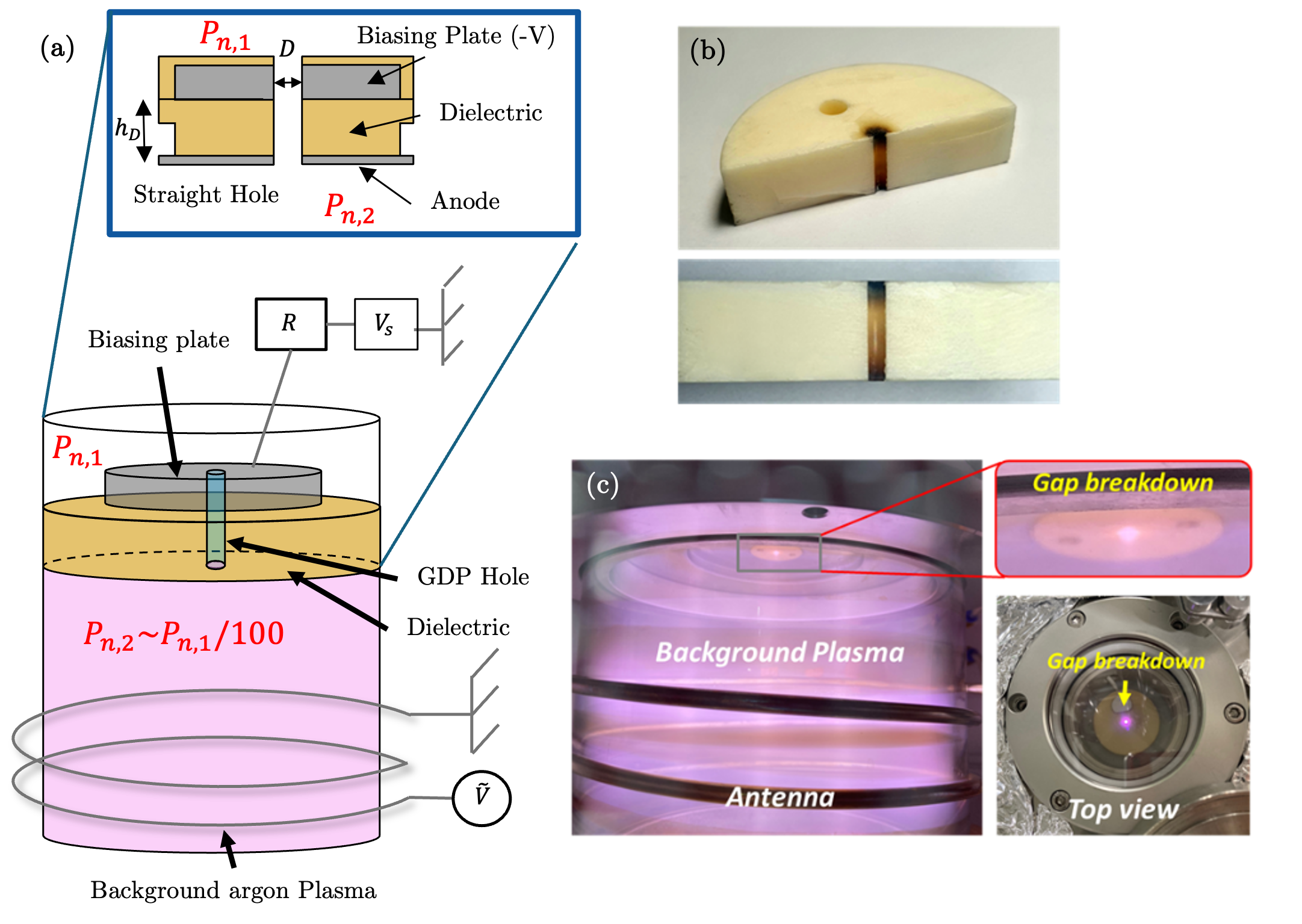}
	\caption{Experimental setup from \refonlinecite{sonUnintendedGasBreakdowns2023}. (a): general schematic with a zoomed-in view of the Gas Distribution Plate (GDP). A pressure $P_{n,1}$ of order of a few \SI{}{\torr} is maintained constant above the GDP. The argon gas leaks through the GDP into the ICP chamber, where the gas pressure is maintained at a pressure $P_{n,2}\approx\SI{40}{\milli\torr}$. (b): Photograph of the dielectric piece, made of alumina $\mathrm{Al}_2\mathrm{O}_3$, separating the electrodes. (c): Photograph of the operating ICP chamber exhibiting an electrical breakdown in the GDP. Figures (b) and (c) are reprinted from Son \textit{et al.}~\citep{sonUnintendedGasBreakdowns2023}, Applied Physics Letters \textbf{123}, 232108 (2023) with the permission of AIP Publishing.}
	\label{Fig_experimental_setup}
\end{figure}

The reference experimental setup is shown in \Cref{Fig_experimental_setup}.
This setup follows \refonlinecite{sonUnintendedGasBreakdowns2023} and was designed specifically to study the occurrence of argon gas breakdowns in showerhead-like configurations.
Two independent mass flow controllers maintain a chosen uniform pressure $P_{n,1}$ and $P_{n,2}=\SI{40}{\milli\torr}$ of argon gas above and below the narrow gap, respectively.
A detailed view of the narrow gap is shown in \Cref{Fig_experimental_setup} (a). 
It is made up of three components.
At the top, a stainless steel cathode is connected to a $\SI{6}{\kilo\ohm}$ resistor and a DC voltage source $V_s$. 
At the bottom, a stainless steel anode faces the ICP chamber and is grounded.
Finally, a block of alumina $\mathrm{Al}_2\mathrm{O}_3$ separates the electrodes and is shown in \Cref{Fig_experimental_setup} (b).
This setup can be operated in two modes: with and without a plasma below the anode.
The first mode operates without any background plasma, i.e., assumes no power in the ICP antenna.
The second regime, not studied in this work, assumes a powered antenna and, thus, an existing steady background plasma that penetrates into the narrow gap.
In both cases, the applied voltage $V_s$ at the DC voltage source is gradually reduced, negatively biasing the cathode $V$.
A breakdown event is detected whenever the current $I$ measured in the external circuit increase exponentially.
In such a case, the cathode voltage $V_C$ given by $V_C=V_s-RI$, abruptly drops.


\begin{figure}[!htb] 
	\centering
	\includegraphics{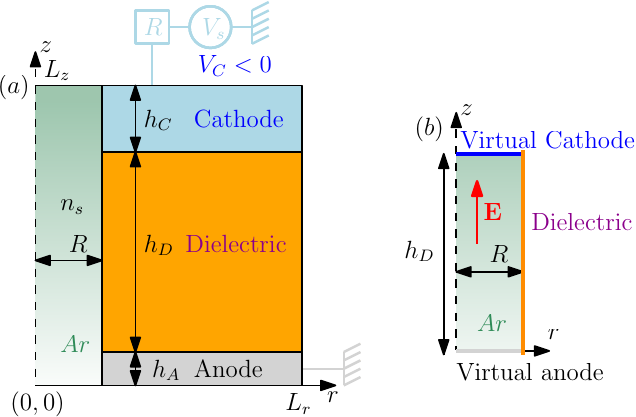}
	\caption{Numerical modeling of the breakdown taking place in the showerhead. (a): 2D modeling using the EDIPIC-2D code~\citep{EDIPIC2DDocMain}. The neutral argon gas is supplied from the top of the narrow gap extending from $z=0$ to $z=L_z$. The ICP chamber is located at $z<0$ and is not depicted. The dashed line represents the symmetry axis. (b): simplified 0D Direct Simulation Monte Carlo (DSMC) model using a custom version of the mini-pic code\citep{powisAccuracyExplicitEnergyconserving2024,powisAcceleratingKineticPlasma2026}. No grid is present, but particles, subject to collision and an imposed axial electric field, are free to travel between two virtual electrodes.}
	\label{Fig_schematic_cylindrical_paper}
\end{figure}

The experimental configuration is modeled using an explicit cylindrical Particle-In-Cell (PIC) model.
Given the low background pressure, PIC is the appropriate approach because the mean free path of electrons can exceed the characteristic dimensions of the system. 
For example, near the entrance of the gap, close to the ICP chamber, the pressure is approximately \SI{100}{\milli\torr}, corresponding to an elastic mean free path of the electron of several millimeters.
The gap itself is narrow, with a radius of $R = \SI{0.5}{\milli\meter}$ and a total length of $h_A + h_D + h_C = \SI{17}{\milli\meter}$, as shown in \Cref{Fig_schematic_cylindrical_paper} (a).
The upper chamber, maintained at high pressure, $P_{n,1}$, and the ICP chamber, maintained at low pressure, $P_{n,2}=\SI{40}{\milli\torr}$, are not modeled directly. 
Instead, their effect is accounted for by a linear density profile imposed between the $z=L_z$ and $z=0$ locations; separate direct simulation Monte Carlo (DSMC) calculations with SPARTA software~\citep{plimptonDirectSimulationMonte2019} show this is a good approximation for such configurations.
Finally, the model reproduces the geometry of the experimental setup.
The \SI{1}{\milli\meter}-thick grounded anode is separated from the \SI{6}{\milli\meter} cathode by a \SI{10}{\milli\meter} alumina block, whose relative permittivity~\citep{chenTemperatureDependentDielectric2004} is $\epsilon_r\approx10$.
In the Townsend regime, gas breakdown occurs at a very low discharge current\cite{raizerGasDischargePhysics1991}, and therefore the external circuit connected to the cathode can be replaced by a Dirichlet boundary condition, for which a constant potential $V_C\approx V_s$ is imposed during the simulation.

For the operating mode considered here (no plasma in the ICP chamber), the simulation is initialized with a uniform seed plasma with very low initial density $n_s=\SI{e12}{\per\cubic\meter}$, $T_{e,0}=\SI{1}{\electronvolt}$, and $T_{i,0}=\SI{300}{\kelvin}$.
The initial conditions are chosen such that space-charge effects are negligible and below breakdown conditions for which the ion density will be $\SI{e12}{\per\cubic\meter}$.
The typical electric field $E\approx len_i/\epsilon_0$ is then at most $\sim\SI{1}{\kilo\volt\per\meter}$, much less than the typical measured electric field due to the voltage drop imposed by the electrodes ($>\SI{65}{\kilo\volt\per\meter}$).
Electrons interact with argon neutrals via elastic, excitation, and ionization processes~\citep{pancheshnyiLXCatProjectElectron2012}, while ion collisions are modeled with charge exchange and elastic scattering processes~\citep{maiorovIonDriftGas2009,phelpsApplicationScatteringCross1994}.

Typically, explicit PIC simulations require the time step $\Delta t$ to resolve the plasma frequency ~\citep{birdsallPlasmaPhysicsComputer1985} to be stable.
However, the densities of charged particles are low enough under perfect breakdown conditions, on the order of $\SI{e12}{\per\cubic\meter}$ for ions and $\SI{e9}{\per\cubic\meter}$ for electrons.
The resulting plasma frequency $\omega_{pe}\sim\SI{5.66e7}{\radian\per\second}$ would impose a time step $\Delta t < 0.2\omega_{pe}^{-1}\sim\SI{e-9}{\second}$.
Therefore, the limiting factor is the total collision frequency $\nu_{tot}$, which is at most \SI{6e10}{\per\second} at a pressure of \SI{6.5}{\torr} at an energy of \SI{15}{\electronvolt} for elastic processes. 
This pressure corresponds to the maximum neutral pressure encountered in the breakdown region near the cathode at $z=h_A+h_D$.
Thus, a time step of $\Delta t = \SI{13.5}{\pico\second}$ is chosen, which ensures $\Delta t \nu_{tot}< 1$.
The grid spacing $\Delta x$ should resolve the Debye length $\lambda_D$ to avoid numerical heating~\citep{birdsallPlasmaPhysicsComputer1985}. 
Because the electron density is sufficiently low, this constraint is also non-restrictive, but the $\Delta x$ value is set to \SI{25}{\micro\meter} to ensure adequate resolution of profiles across the $R=\SI{0.5}{\milli\meter}$ radial direction. 

\subsection{Secondary electron emissions}
\label{sec_1_sub_sec_see_yield_law_review_discussion}

\subsubsection{True secondary electron emissions}

In our previous publication \refonlinecite{sonUnintendedGasBreakdowns2023},  it was observed that the condition of the wall was shown to affect the breakdown voltage.
Therefore, detailed models of Secondary Electron Emission (SEE) processes were included.
SEE, due to ion bombardment, occurs at the cathode with a constant yield of $\gamma_C=0.07$ assumed for a clean stainless steel~\citep{phelpsColdcathodeDischargesBreakdown1999}.
Ion-induced SEE~\citep{rajopadhyeIonSecondaryElectron1986} could also occur at the surface of the alumina block. 
However, the corresponding yield is typically below 0.05–0.1 for the incident energies considered here and is negligible compared to electron-induced SEE, whose yields can readily exceed unity~\citep{weiSecondaryElectronEmission2023a,wangUltralowElectronEmission2022,lofflerComprehensiveAnalysisElectron2023}. 
Therefore, only electron-induced SEE is included for the dielectric side walls.
True SEE, which are electrons that stem from the material after a sufficiently incident electron impact the wall, can be modeled in several ways~\citep{dunaevskySecondaryElectronEmission2003,barralWallMaterialEffects2003,ludwickNewFitSecondary2018}.
To balance simplicity and physical fidelity, we adopt Vaughan's law~\citep{vaughanNewFormulaSecondary1989}, which is widely used to model gas breakdown and multipactor physics~\citep{iqbalRecentAdvancesMultipactor2023,garnerTutorialTheoreticalComputational2020}.

\subsubsection{Elastic and inelastic backscattered electron emissions}

A second source of electrons originating from the wall comes from the elastic and inelastic backscattering of incident electrons.
A comprehensive treatment, based on Monte Carlo calculations, is described in \refonlinecite{furmanProbabilisticModelSimulation2002}.
In this model, the yields of all three emitted-electron populations — true secondaries, elastically backscattered, and rediffused — can be obtained, but at the cost of fitting 42 parameters to experimental data.
It has been used successfully for electric propulsion modeling in \refonlinecite{taccognaThreedimensionalParticleincellModel2018}.
To avoid tedious Monte Carlo calculations, Oswald \textit{et al.}~\citep{oswaldMultipleScatteringTheory1993} proposed an analytical theory, depending on inputs from atomic scattering data, specifically for elastically backscattered electrons. 
Later improved by Jablonksi~\citep{jablonskiAngularDistributionElastic2014}, this model was also successfully used for electric propulsion applications~\citep{villemantMeasurementsElectronEmission2019,villemantUseDetailedElectron}.

At low energy ($<10-\SI{20}{\electronvolt}$), elastically backscattered electrons are the main source of SEE and their yield can reach unity~\citep{taccognaThreedimensionalParticleincellModel2018,ciminoCanLowEnergyElectrons2004,bronshteinVtorichnayaElektronnayaEmissiya1969}.
Therefore, elastically backscattered electrons are expected to dominate at lower reduced electric field values $E/N$, whereas true SEE is preferentially emitted at higher values $E/N$.
Given this uncertainty of the experimental data available at low energy~\citep{andronovSecondaryElectronEmission2013,andronovSecondaryElectronEmission2014}, and acknowledging its importance, the SEE yield for elastically backscattered electrons is taken from \refonlinecite{lofflerComprehensiveAnalysisElectron2023} and modeled as an exponential decrease as a function of energy, independent of the incidence angle.
This law remains simple, but has the same shape and behavior as more complex and comprehensive models~\citep{furmanProbabilisticModelSimulation2002}.
It is expected however that fitting the right branch of the Paschen curve, where elastically backscattered are the main source of secondaries, will be more challenging than the left branch as the true secondary yield is easier to measure.
We also highlight the fact that in other fields, such as electric propulsion~\citep{barralWallMaterialEffects2003}, SEE models were mostly focused on true secondaries as the average electron can easily reach \SI{100}{\electronvolt}~\citep{villafana3DParticleincellStudy2023,boeufTutorialPhysicsModeling2017}.

Inelastically rediffused electrons are modeled with a simple empirical law.
The corresponding yield is assumed to be a fixed fraction of the true SEE yield~\citep{gopinathMultipactorElectronDischarge1998}.

The yield model for the three SEE populations is detailed in \Cref{appendix_see_vaughan_law}.

\subsection{SEE model}
\label{appendix_see_vaughan_law}

The true secondaries yield is modeled using the Vaughan formulation~\citep{vaughanNewFormulaSecondary1989}:

\begin{equation}
\gamma_t(E,\theta)
=
\gamma_{\max}(\theta)
\left[
v(E,\theta)\,
\exp\!\left(1 - v(E,\theta)\right)
\right]^k
\label{eq:vaughan}
\end{equation}

with

\begin{equation}
v(E,\theta)
\begin{cases}
0, & E < E_0 \\
\frac{E - E_0}{E_{\max}(\theta) - E_0}, & E \geq E_0,
\end{cases}
\label{eq:vaughan_v}
\end{equation}


\begin{equation}
E_{\max}(\theta)
=
E_{\max,0}
\left(
1 + \frac{k_s}{2\pi}\,\theta^2
\right),
\qquad
\gamma_{\max}(\theta)
=
\gamma_{\max,0}
\left(
1 + \frac{k_s}{2\pi}\,\theta^2
\right)
\label{eq:vaughan_emax}
\end{equation}

\begin{equation}
k =
\begin{cases}
0.62, & E < E_{\max}(\theta) \\
0.25, & E > E_{\max}(\theta),
\end{cases}
\label{eq:vaughan_k}
\end{equation}

\noindent where $\theta$ is the incidence angle, $E_{\max,0}$ is the energy at which the maximum yield $\gamma_{\max,0}$ is reached at $\theta=\SI{0}{\degree}$, $E_0$ is the emission threshold energy and $k_s$ a smoothness parameter varying from 0 (extremely rough) to 2 (perfectly polished).

The inelastic backscattering contribution is taken as a fixed
fraction of the Vaughan yield~\citep{gopinathMultipactorElectronDischarge1998}:

\begin{equation}
\gamma_{in}(E,\theta) = r_{in}\,\gamma_t(E,\theta)
\label{eq:see_inelastic}
\end{equation}

Here is the $r_{in}=0.07$ is the fixed fraction chosen in this model. 

The elastic reflection yield is modeled from the formulation proposed in \refonlinecite{lofflerComprehensiveAnalysisElectron2023}:

\begin{equation}
\gamma_{el}(E)=(\gamma_{el,\max}-\gamma_{el,\infty})\exp\left({-\beta E}\right)+\gamma_{el,\infty}
\label{eq:see_elastic}
\end{equation}

\noindent where $\gamma_{el,\max}$ is the maximum yield for the elastically backscattered electrons, $\gamma_{el,\infty}$ is the yield at high energy and $\beta$ is the decay energy rate.

Finally, the total SEE yield is

\begin{equation}
\gamma_{\mathrm{tot}}(E,\theta) =
\gamma_{el}(E,\theta)+\gamma_{in}(E,\theta)+\gamma_t(E,\theta)
\label{eq:see_total}
\end{equation}

\subsection{Limitations due to computational cost}
\label{sec_1_subsec_2_model_simplification}

Although it is sufficient and practically adequate under the conditions considered, the two-dimensional particle-in-cell (2D PIC) modeling described in \Cref{sec_1_subsec_1_experiment_main_assumption} is subject to several limitations.

In the experiment, the Paschen curve was determined by ramping down the cathode voltage until a current was measured in the external circuit.
In PIC simulations, the Paschen curve can be established by applying different cathode voltages.  
Correspondingly, three scenarios are possible~\citep{raizerGasDischargePhysics1991}.
If $|V_C|<V_B$, where $V_B$ is the breakdown voltage, then the discharge cannot sustain itself, leading to the population decay of the charged species initially present.
For $|V_C|>V_B$, charged particles multiply rapidly until the gas discharge is transformed to a glow discharge.
At $|V_C|\approx V_B$, the system remains in the Townsend discharge regime.
The charged particle densities are low, and the electric field profile is constant and depends only on the boundary conditions.
A steady self-sustained current can be measured, and the charged particle multiplication is approximately exactly compensated for by wall losses. 

In practical implementations, identification of the Townsend discharge regime necessitates allowing the generated ions to traverse the interelectrode gap and arrive at the cathode over multiple ion transit times.
For the present pressures and electric field values, and since the ion cross section for charge exchange is mostly constant at \SI{40e-20}{\square\meter}, the mean free path $\lambda_i$ varies from $\sim$15 to \SI{150}{\micro\meter} and is much smaller than the length of the gap. 
Therefore, the average ion speed is on the order of $\sqrt{2eE\lambda_i/m_i}\sim$1-\SI{3}{\kilo\meter\per\second} and for a gap length of \SI{1}{\centi\meter}, a PIC simulation should last between 10 and \SI{30}{\micro\second} for three ion transit times.
For a 2D PIC simulation, assuming the code can achieve 100 iterations per second, which are typical observed performances for this case, that would require at least 15 days of calculation.

However, as mentioned in \Cref{sec_1_sub_sec_see_yield_law_review_discussion}, a detailed SEE model with some unknown parameters is necessary to account for the effects of plasma wall interaction, especially in this elongated geometry, where the length to radius ratio $h_D/R=20$ makes radial losses significant.
The adopted SEE yield model, described in \Cref{appendix_see_vaughan_law}, has eight parameters: four for true secondaries ($E_0, E_{\max,0}, \gamma_{\max,0},k_s$), three for elastically backscattered electrons ($\gamma_{el,\max}, \gamma_{el,\infty}, \beta$) and one for inelastically rediffused electrons $r_{in}$.
Although recent alumina measurements~\citep{lofflerComprehensiveAnalysisElectron2023} are available, external factors such as gas adsorption~\citep{yangCharacteristicsSecondaryElectron2025,phelpsColdcathodeDischargesBreakdown1999}, surface roughness~\citep{yangMethodNumericallyDetermine2021,sonUnintendedGasBreakdowns2023}, and cleanliness~\citep{andronovSecondaryElectronEmission2013} are likely to affect the effective SEE yield and hence the breakdown voltage.
For precise modeling, surface-material-specific SEE yields should be used~\citep{beckfeldEffectiveSecondaryElectron2025}.

Calibrating these parameters requires running PIC simulations for a given parameter set and comparing the resulting Paschen curve to experimental data from \refonlinecite{sonUnintendedGasBreakdowns2023}. 
Manual trial-and-error tuning is time-consuming and inefficient.
We now describe the two-step strategy that we developed that is used to speed up this process.

\subsection{Efficient calibration SEE parameters}
\label{subsec_calibration_process}

\subsubsection{Model reduction for computational speed-up}

The first improvement is to speed up the PIC simulation by noting that, since the Debye length is very large, the Poisson equation, a traditional bottleneck in PIC codes~\citep{villafana3DParticleincellStudy2023}, only depends on the boundary conditions and is reduced to a Laplace equation.
The Laplace equation needs to be solved only once. 
Taking advantage of this property, the Poisson solver is turned off and a single 2D PIC simulation with the EDIPIC-2D code~\citep{EDIPIC2DDocMain} runs in a few hours on the Perlmutter supercomputer using 64 CPU cores instead of two weeks.
In the present case, the electric field is mostly constant and uniform, as the diameter of the electrode is substantially greater than the length of the gap~\citep{lisovskiyElectricFieldNonuniformity2017a,lisovskiyModelingGasBreakdown2022}.
Furthermore, this approach eliminates the requirement for an explicit computational grid, allowing the two-dimensional simulation to be replaced by an equivalent test-particle configuration, as illustrated in \Cref{Fig_schematic_cylindrical_paper}(b), implemented using the Python mini-PIC code~\citep{powisAcceleratingKineticPlasma2026,powisAccuracyExplicitEnergyconserving2024}.
In this approach, the particles still collide with a non-uniform background gas, whose density depends on the local axial position $z$. 
The electric field is imposed and assumed to be uniform and purely axial, which is close to the actual conditions in the 2D setup.
The positions of the particles are confined within a virtual spatial domain.
For radial locations with $r>R$, ions are absorbed, while electrons can generate secondary electrons according to the SEE model adopted in \Cref{appendix_see_vaughan_law}. 
For axial positions with $z>L_z$, electrons are absorbed, while ions can produce secondary electrons with a constant yield $\gamma_C=0.07$.
For $z<0$, particles are removed from the simulation (all electrons eventually absorbed by the metal anode and ions do not enter this region).
Because the overall simulation time is constrained by the transit of ions through the interelectrode region, we initialize $N_0$ = 10000 ion macroparticles at a small axial offset from the virtual cathode, without electrons present. 
As ions reach the cathode, secondary electrons are emitted and accelerate toward the virtual anode, leading to multiple ionization events. 
The newly created ions will then travel again to the virtual cathode plane, which will lead to secondary electrons. 
Under breakdown conditions, the system reaches a steady state, meaning that the number of ions remains constant over time.
For all pressure profiles, we empirically observe that if the ion number stays close to $N_0$ for about \SI{2}{\micro\second}, the breakdown conditions are highly probable. 
Thus, we can avoid performing the entire 10–\SI{30}{\micro\second} simulation. 
Finally, we also accelerate the code using the Numba library~\citep{lamNumbaLLVMbasedPython2015} that just-in-time compilation to optimize computationally intensive collision and secondary electrons modules.
This streamlined setup removes the overhead of 2D modeling in simulating the Poisson equation and collecting particle charges on the grid and cuts the effective simulation time to less than \SI{10}{\minute} on a single CPU core.
Mini-PIC has been verified against the 1D benchmark of Turner \textit{et al.}~\citep{turnerSimulationBenchmarksLowpressure2013}, and the aforementioned modifications for breakdown simulations have been validated for a standard planar setup, as shown in \Cref{appendix_planar}.

\subsubsection{Constraints on SEE parameters and Bayesian optimization framework}

However, model-based acceleration by itself is not enough to quickly identify the eight unknown SEE law parameters. 
To reduce the search space, we assume a fixed fraction of inelastically backscattered electrons ($r_{in}=0.07$), and a roughness parameter corresponding to a polished wall ($k_s=2$). 
The contribution of inelastically scattered electrons is a small fraction compared to the other two groups (true secondary and elastically scattered) and does not affect the breakdown voltage much.
We use an additional constraint based on available experimental data for alumina from \refonlinecite{lofflerComprehensiveAnalysisElectron2023} and impose that the total yield reaches a maximum $\gamma_{tot}(E_{\max},\theta=0)=2.66$ at $E_{\max}=\SI{280}{\electronvolt}$, which can be rewritten as \Cref{Eq_condition_yield}:

\begin{equation}
	\gamma_{tot}(E_{\max},\theta=0)=\gamma_{\max,0}(1+r_{in})+\gamma_{el,\infty}.
	\label{Eq_condition_yield}
\end{equation}
 
\begin{figure}[!htb] 
	\centering
	\includegraphics{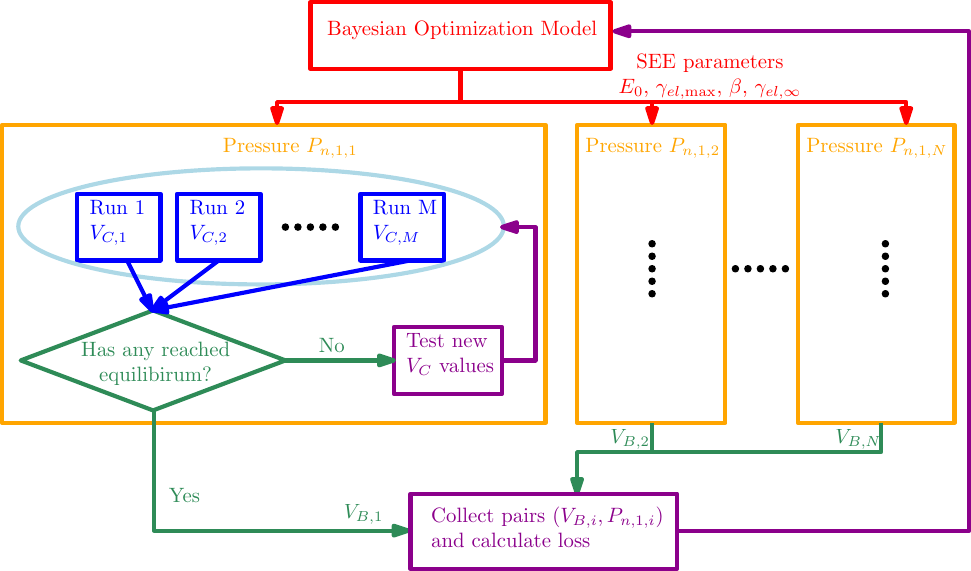}
	\caption{BO coupled with the test-particle model. The optimizer iteratively updates the SEE parameters by evaluating the model at selected pressures $P_{n,1,i}$, analyzing the resulting voltages $V_{C,i}$, and minimizing a loss function until convergence.}
	\label{Fig_Bayesian_optimization}
\end{figure}

Four parameters, $E_0, \gamma_{el,\max}, \beta$ and $\gamma_{el,\infty}$ remain undetermined. 
Here, $E_0,$ is the emission threshold energy for true secondaries, and the remaining three determine the elastic scattering SEEY (shown in \Cref{eq:see_elastic}).
A Bayesian Optimization (BO) algorithm is coupled with the test-particle model described above to automatically search for four parameters of the elastic scattering SEEY, as illustrated in \Cref{Fig_Bayesian_optimization}.

The optimizer uses a Gaussian Process (GP) surrogate model with the Expected Improvement acquisition function, which inherently balances exploration and exploitation. 
The GP framework is chosen for its robustness, flexibility, and ability to provide predictive uncertainty estimates for smooth, expensive-to-evaluate objective functions.
This approach follows established BO methodologies for expensive black-box problems~\citep{snoekPracticalBayesianOptimization,shahriariTakingHumanOut2016,frazierBayesianOptimization2018,brochuTutorialBayesianOptimization}.
The optimizer suggests the four SEE parameters, which are used in $N$ sets of simulations, each of them assuming a preset top pressure $P_{n,1,i}$.
For each of these sets, an iterative procedure determines the corresponding breakdown voltage $V_{B,i}$, using the reduced accelerated test-particle model described earlier. 
The latter is then used to compute the normalized loss function $L$ to be minimized by the optimizer:

\begin{equation}
	L = \frac{\sum_{i=1}^N(V_{B,i}-V_{exp,B,i})^2}{\sum_{i=1}^NV_{exp,B,i}^2},
	\label{Eq_loss_function}
\end{equation}

\noindent where $V_{exp,B,i}$ is the experimental breakdown voltage. 
The four parameters have a predefined search interval as shown in \Cref{Table_SEE_params}. 
The maximum elastic yield must be between 0 and 1 and the threshold energy for true SEE was allowed to reach values up to \SI{50}{\electronvolt}.
The other elastic yield parameters, $\gamma_{el,\infty}$ and $\beta$, were reported to be close to \SI{e-3}{} and \SI{e-2}{\per\electronvolt}~\citep{lofflerComprehensiveAnalysisElectron2023}, but a conservatively wide search interval was used to avoid excluding the optimum.
 
The surrogate was initialized with 25 randomly sampled points. This is fewer than the commonly recommended $10d$ points, where $d$ is the number of parameters~\citep{jonesEfficientGlobalOptimization1998,loeppkyChoosingSampleSize2009}.
It was sufficient here because the subsequent adaptive sampling refines the surrogate where it matters.
For our study, $N=47$ data points from the experimental Paschen curve were selected to compute the loss function at each iteration. 
Although a smaller number may suffice, this choice reduces the influence of any individual noisy or outlying point and ensures that both branches of the Paschen curve, governed by different physics, are adequately represented during the optimization.

The convergence criterion is set to \SI{5e-3}{}. 

\begin{table}[!htb]
	\begin{center}
    	\ra{1.3} 
    	\begin{tabular}{@{}  l l l l l @{}}
    	
        	\toprule
        	Parameters & \text{Symbol} & Value & Unit & Search interval  \\
        	\midrule
        	\multicolumn{5}{c}{\textbf{Found by the optimizer}}  \\
        	\cmidrule{1-5}

        	Maximum elastic yield & $\gamma_{el,\max}$ & \SI{6.02e-1}{} & --- &[0,1]  \\

			Elastic yield at high energies & $\gamma_{el,\infty}$ & \SI{2.32e-2}{} & --- & [0,0.1]\\
        	
        	Decay energy rate for elastic SEE  & $\beta$ & \SI{1.34e-2}{} &\SI{}{\per\electronvolt} & [0,0.1]  \\
        	
        	Emission threshold energy for true SEE  & $E_0$ & 50 &\SI{}{\electronvolt} & [0,50] \\ 	        	           	   

        	\midrule
        	\multicolumn{5}{c}{\textbf{Inferred or fixed parameter}}  \\
        	\cmidrule{1-5}
      	        	        	
        	Maximum true SEE yield & $\gamma_{\max,0}$ & \SI{2.46}{} &  --- & \\    

        	Energy of maximum true SEE yield & $E_{\max,0}$ & \SI{280}{} & \SI{}{\electronvolt} & \\            	
        	
        	Fraction of inelastic yield & $r_{in}$ & \SI{0.07}{} & ---&   \\           	
        	
        	Smoothness & $k$ & \SI{2}{} & --- &  \\  	        	
      	        	        	
        	\bottomrule
	    \end{tabular}
	\end{center}
    \caption{Final SEE parameters, either found by the optimizer or inferred from it with the remaining parameters fixed.}
    \label{Table_SEE_params}	
\end{table}

\section{Results on test particle simulations}
\label{section_2_results}

\subsection{Convergence of the Bayesian optimization process}

The optimizer requires 81 iterations, equivalent to more than 20,000 short test-particle simulations, and converges in three days. 
The parameters are summarized in \Cref{Table_SEE_params}.

\begin{figure}[!htb] 
	\centering	
	\includegraphics{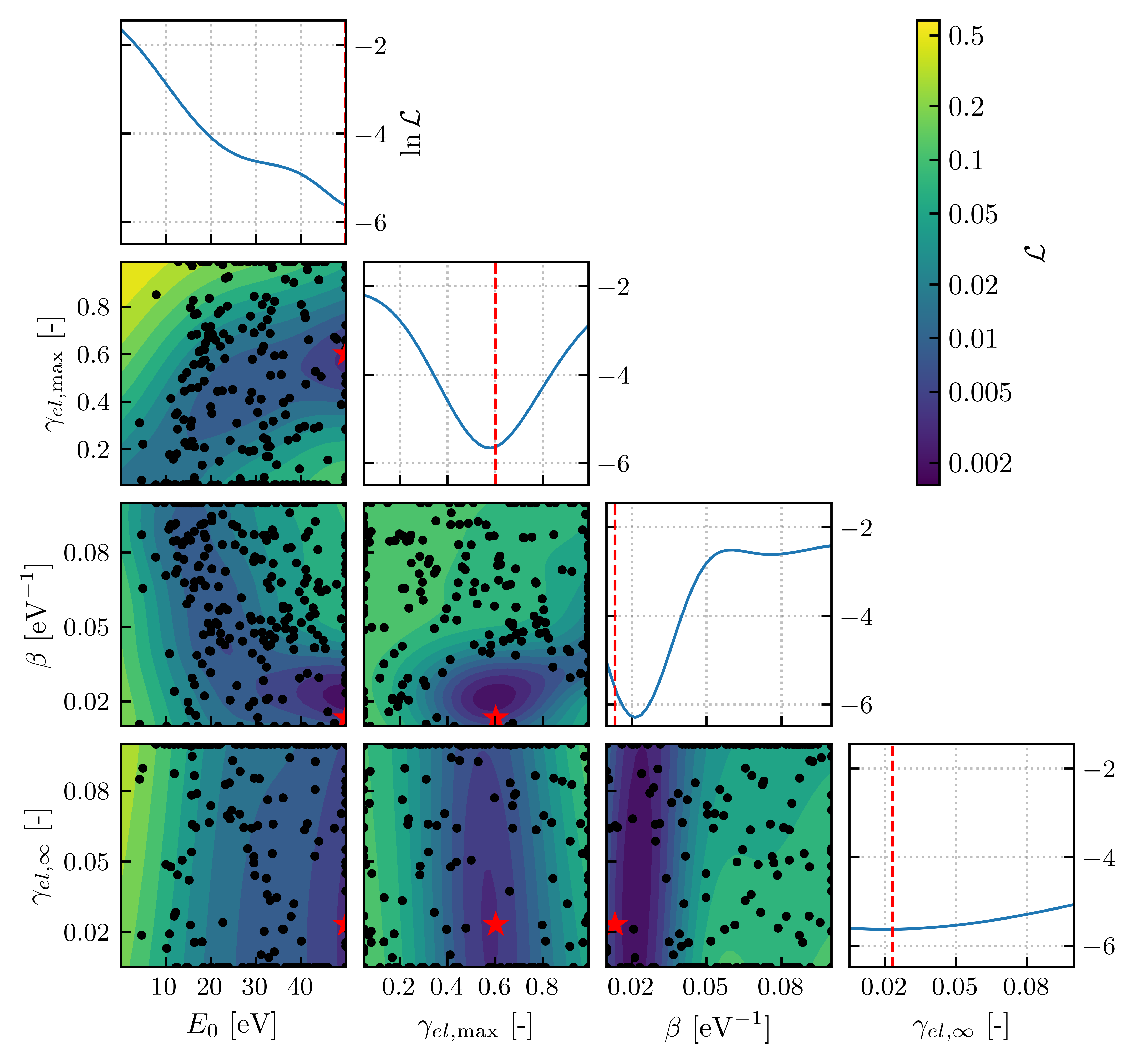}
	\caption{Partial dependance plot of the loss function $L$ for the optimized parameters $E_0, \gamma{el,\max}, \beta$ and $\gamma_{el,\infty}$. The loss function is based on the surrogate model found by the optimizer. For a given subplot, the parameters that are not shown are set to their best-found value. On each 2D map, the black dots represent the sampled points for two selected parameters and the red star is the best found parameter. On the 1D diagonal plot, the vertical red line is the best-measured pick.} 
    \label{Fig_BO_partial_dependance}
\end{figure}

In \Cref{Fig_BO_partial_dependance}, the partial dependence plot shows how the parameters have been sampled by the optimizer.
The loss, computed by the surrogate model, highlights key insights. 
First, the elastic yield at high energy, $\gamma_{el,\infty}$, has little effect on the loss. 
Indeed, the average energy of electrons hitting the wall is below \SI{100}{\electronvolt}, so the SEE yield of high-energy electrons does not affect the loss and hence the breakdown voltage.
Furthermore, the maximum yield $\gamma_{el,\max}$ seems to converge to a neighborhood of \SI{6.02e-1}{}, while the best decay energy rate $\beta$ was found to be a small value of \SI{1.34e-2}{\per\electronvolt}.
Therefore, at \SI{50}{\electronvolt}, the elastic yield is reduced by $\sim50\%$.
Finally, the energy threshold for the true SEE yield leads to the best results when it is generally larger, hitting the upper bound of \SI{50}{\electronvolt} in the present simulation. 

A better interpretation of these values and the optimizer findings becomes clearer when analyzing the best obtained Paschen curve in \Cref{Fig_BO_optimize_3_points}.

\subsection{Paschen curve and SEE law}
\label{subsection_paschen_see_law}
\begin{figure}[!htb] 
	\centering	
    \includegraphics{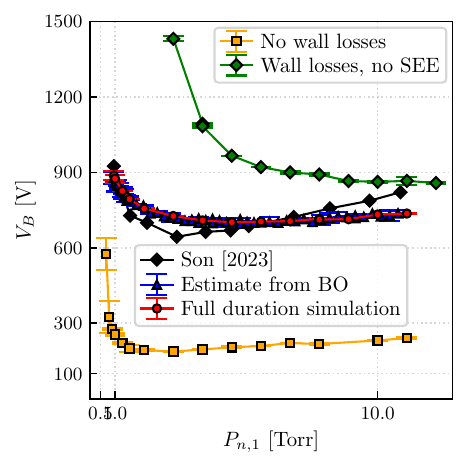}
	\caption{Comparison between the experimental Paschen curve reported in \refonlinecite{sonUnintendedGasBreakdowns2023}, the breakdown voltage predicted by the BO method, and the Paschen curve derived from the full-time \SI{20}{\micro\second} simulations. Paschen curves without wall losses, and with wall losses but no SEE, are also shown.}
    \label{Fig_BO_optimize_3_points}
\end{figure}

The Bayesian optimization (BO) workflow, using test particle simulations of \SI{2}{\micro\second} and the SEE law of \Cref{Table_SEE_params}, provides an estimate of the Paschen curve as shown in \Cref{Fig_BO_optimize_3_points}.

\noindent This estimate is then verified by running longer test particle simulations of \SI{20}{\micro\second}, sufficient for several ion transit times.
The agreement between both Paschen curves is excellent.
This validates the accuracy of the present workflow in efficiently generating multiple test particle simulations used by the Bayesian optimizer to estimate the breakdown voltage. 
Although the optimizer reproduces the left branch of the Paschen curve with high accuracy, the minimum and right branches show discrepancies of up to 10\%. 
This level of agreement is reasonable given the experimental variability of the breakdown measurements under these conditions.
For comparison, test particle simulations are also conducted to determine the Paschen curves without wall losses (particles are all specularly reflected at the wall) and with wall losses but no SEE.
As highlighted experimentally by Lisovskyi \textit{et al.}~\citep{lisovskiyDcBreakdownLow2011}, when only wall losses are present, the breakdown voltage increases and the resulting Paschen curve is shifted upward to the right.
Indeed, the first Townsend coefficient $\alpha$ is effectively reduced by wall losses $\frac{D_e}{\mu_eE}\left(\frac{j_{0,1}}{R}\right)^2$~\citep{kolobovTransitionTownsendDischarge1994}, where $D_e$ is the traverse electron diffusion coefficient, $\mu_e$ the electron mobility, $E$ the electric field, $R$ the radius and $j_{0,1}=2.4$, the first root of the Bessel function of order zero.
With SEE, wall losses are partially compensated, and the resulting Paschen curve lies between the no-wall-loss curve and the pure wall-loss curve.
Analytically estimating the effect of SEE on wall losses and on the breakdown voltage remains challenging, since the SEE comprise three populations, each with a different emission energy.

\begin{figure}[!htb] 
	\centering
	\includegraphics{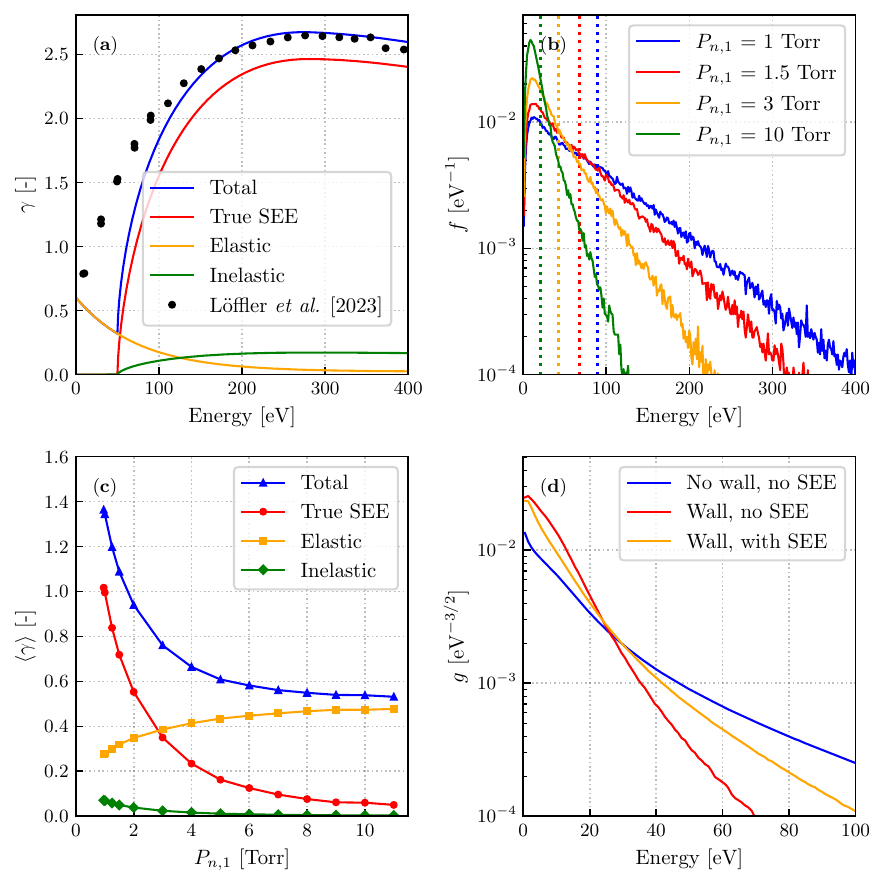}
	\caption{(a) SEE law obtained by BO shown at a normal angle. (b) Spatially averaged normalized EEDF collected at the wall for different top pressure $P_{n,1}$ values. Colored vertical dashed line denote the average electron energy. (c) Mean secondary-electron emission (SEE) yield $\langle\gamma\rangle$, decomposed into inelastic, elastic, and true-SEE contributions, as well as the total yield, as a function of the top pressure $P_{n,1}$. (d): Spatially averaged, normalized electron probability distribution function, EPDF, in the volume at $P_{n,1}=\SI{3}{\torr}$ for three cases: presence of the side wall with SEE, wall without SEE, and no wall/no SEE.}
    \label{Fig_SEE_law_3_points}
\end{figure}

The SEE law tabulated in \Cref{Table_SEE_params} is illustrated at a normal incidence angle in \Cref{Fig_SEE_law_3_points} (a).
The total yield at energies greater than \SI{130}{\electronvolt}, is mostly constrained by \Cref{Eq_condition_yield} and matches the experimental measurements reported in \refonlinecite{lofflerComprehensiveAnalysisElectron2023}.
For energies lower than \SI{100}{\electronvolt}, the predicted yield is generally lower.
Such a discrepancy is again expected given the difficulty in accurately measuring SEE yields at low energies, which are also highly dependent on the operating conditions, the state of the wall surface, in particular species adsorbed on the wall. 
The breakdown conditions are highly sensitive to the SEEY curve where it crosses the unity and thus there is strong correlation between the two. 
The breakdown voltage and that energy value as explained below.



The mean (averaged) SEE yield values are calculated for each top pressure value, $P_{n,1}$, using the Electron Energy Distribution Function (EEDF) shown in \Cref{Fig_SEE_law_3_points} (b) and the Electron Angle Distribution Function (not shown here), as presented in \Cref{Fig_SEE_law_3_points} (c).

On the right branch of the Paschen curve, for $P_{n,1}>\SI{3}{\torr}$, the mean free path of the electron, $\lambda$, for excitation and ionization is a few hundred micrometers.
The energy gain $E\lambda$, where $E=V_B/L$, is then of the order of 20-\SI{30}{\electronvolt}, which is consistent with the average energy that can be computed from \Cref{Fig_SEE_law_3_points} (b).
As a result, low-energy electrons predominantly strike the wall, so elastic reflections constitute the dominant SEE mechanism, consistent with earlier findings~\citep{andronovSecondaryElectronEmission2013}. 

On the left branch ($P_{n,1}<\SI{3}{\torr}$), the situation reverses. 
Electrons undergo fewer inelastic collisions: $\lambda$ approaches \SI{1}{\milli\meter}, 
and the energy gained between collisions rises to \SIrange{80}{100}{\electronvolt}. 
The average impact energy extracted from \Cref{Fig_SEE_law_3_points}~(b) follows the same trend, reaching a maximum of \SI{95}{\electronvolt} at $P_{n,1}=\SI{1}{\torr}$. 
Under these conditions, the true SEE processes dominate.
In addition, the mean yield can exceed 1.0, so the wall acts as a net electron source, which is essential to maintain breakdown. 
In reality, the dielectric surface accumulates positive charges over time, and the surface charge rate $\dot{\sigma}$ was found to be $\sim$ \SI{50}{\micro\ampere\per\square\meter\per\second}.
This field eventually pulls newly emitted secondary electrons back toward the surface, effectively lowering the effective SEEY to 1. 
This positive charge accumulation eventually saturates and can alter the breakdown process at later stages of plasma development. 
In the early stages of breakdown, the surface charge is negligible, and the produced radial electric field in the gap is essentially zero.
Indeed, it would take $T=\SI{100}{\micro\second}$ for the radial electric field strength to reach $\dot{\sigma}T/(\epsilon_0\epsilon_r) = \SI{50}{\volt\per\meter}$.
The change in radial electric field is negligible over the time scale of this study.
In a previous study, Lisovskiy \textit{et al.}~\citep{lisovskiyElectricFieldNonuniformity2017a} pointed out that wall charging could affect the breakdown voltage by inducing a radial electric field that enhances electron losses.
This can occur if, in experiment, the voltage change rate is slow enough such that the side wall has sufficient time to charge over numerous ion transit times. 
In their study, Lisovskiy \textit{et al.} conducted long simulations \SI{e5}{\micro\second} to highlight this effect. 
Although wall charging may affect breakdown in this geometry, resolving it would require simulation times far beyond those considered here. 
We therefore neglect it and focus on the method for extracting SEE coefficients from measured breakdown voltages.
The full 2D model, which inherently includes charge accumulation, also shows no increase in the radial electric field for the given time range. 


\Cref{Fig_SEE_law_3_points} (d) illustrates how wall losses and secondary electron emission (SEE) affect  the global Electron Probability Distribution Function (EPDF), i.e., averaged within the entire volume. 
In all configurations, electrons  emitted from the virtual cathode were assumed to have energy \SI{1}{\electronvolt}, and the upper pressure is fixed at $P_{n,1}=\SI{3}{\torr}$ and the electric field at $E=V_B/L$, with the breakdown voltage set at $V_B = \SI{726}{\volt}$. 
Besides the reference breakdown case, we also study a configuration without any wall losses and a third configuration with the fully absorbing wall without any SEE.
Without any radial losses, a large population of energetic electrons is present and the test particle simulation provides an estimated ionization rate $k_i=\SI{7.39e-14}{\cubic\meter\per\second}$ following \Cref{Eq_ionzation_rate}:

\begin{equation}
    k_i = \langle \sigma_i \cmtextItal{v}_e \rangle,
    \label{Eq_ionzation_rate}
\end{equation}

\noindent where $\sigma_i$ is the ionization cross section and $\cmtextItal{v}_e$ the electron speed, and the bracket operator $\langle \cdot \rangle$ denotes the average over the EEDF.
When radial losses occur in the absence of SEE, a large fraction of energetic electrons is lost to the wall, yielding an ionization rate of $k_i=\SI{2.01e-14}{\cubic\meter\per\second}$. 
Similar depletion of the high-energy tail by wall losses has been previously reported~\citep{kaganovichElectronBoltzmannKinetic2000}, and leads to a higher breakdown voltage as reported in \refsonlinecite{kolobovTransitionTownsendDischarge1994,lisovskiyDcBreakdownLow2011}.
To reach breakdown conditions, SEE is necessary to replenish the tail and increase the ionization rate to $k_i=\SI{4.19e-14}{\cubic\meter\per\second}$. 
Therefore, SEE effectively reduces the breakdown voltage when wall effects are important. 

\begin{figure}[!htb] 
	\centering
    \includegraphics{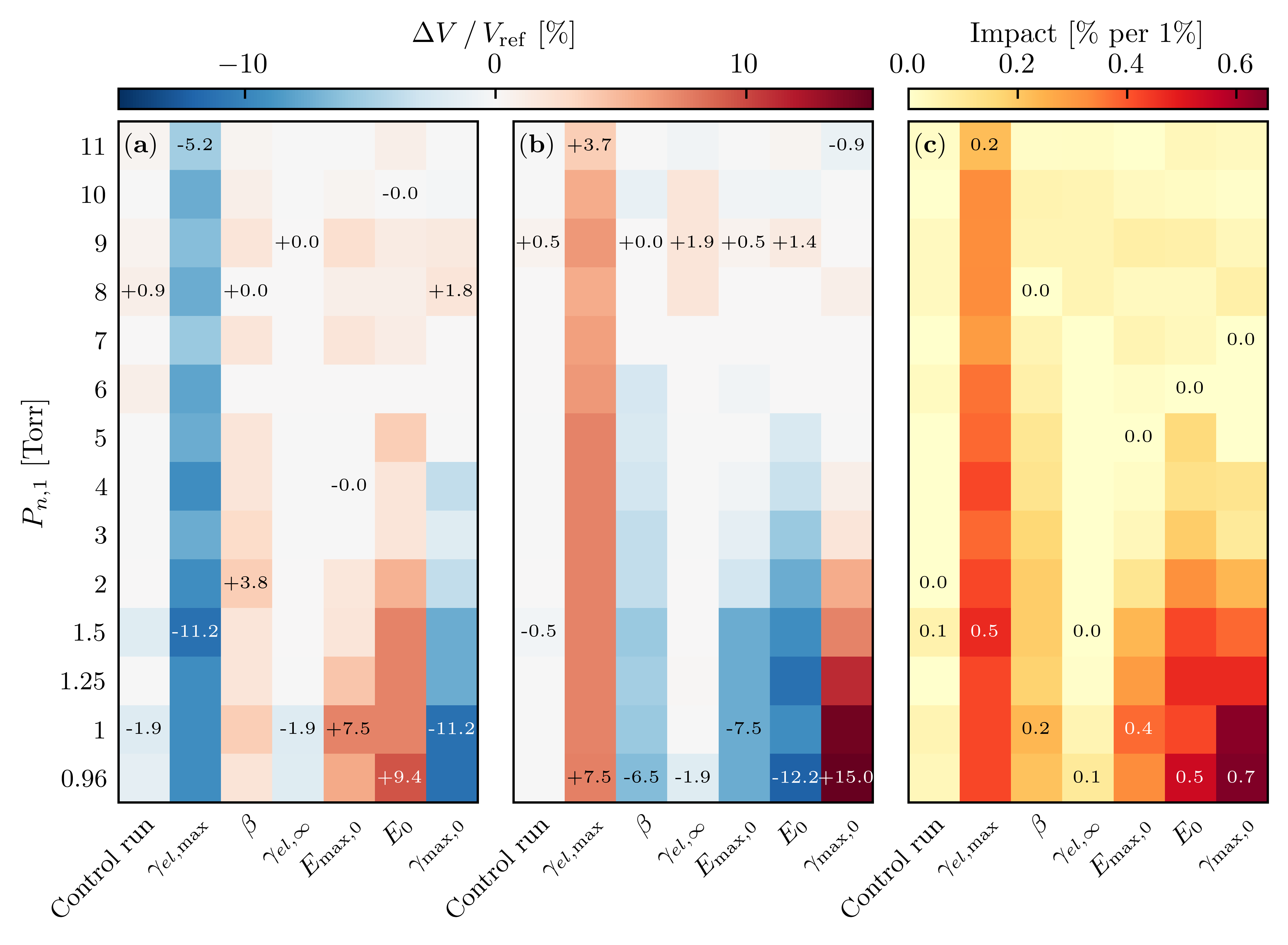}
	\caption{Sensitivity analysis of the SEE parameters from \Cref{Table_SEE_params} at different pressures $P_{n,1}$. Each parameter is individually varied by (a) $+20\%$ and (b) $-20\%$, respectively, while keeping the other quantities fixed. The subsequent change in percentage corresponding to the new breakdown voltage is reported. (c): mean variation of the breakdown voltage for a 1\% variation of a given parameter. Noise level is inferred from the control run row, for which no parameters have been perturbed.}
    \label{Fig_sensitivity_analysis}
\end{figure}

The impact of the SEE parameters of \Cref{Table_SEE_params} on the Paschen curve in \Cref{Fig_SEE_law_3_points} is assessed by a sensitivity analysis shown in \Cref{Fig_sensitivity_analysis}.
The numerical noise due to Monte Carlo processes is estimated by rerunning test particle simulations with the same input parameters.
The breakdown voltage change was found to be 2\% at most, meaning that any variation below this value can be attributed to numerical noise instead of the change of the considered SEE parameter.
Therefore, it can be inferred that the elastic yield at high energy $\gamma_{el,\infty}$ has no effect on the Paschen curve, which is consistent with the previous finding of \Cref{Fig_BO_partial_dependance}.
The right branch of the Paschen curve, for $P_{n,1}>\SI{3}{\torr}$, is mainly sensitive to one parameter, $\gamma_{e,\max}$.
In contrast, the left branch can also be affected by the true SEE parameters $E_0, E_{\max,0}, \gamma_{\max,0}$, the former two are fixed and not varied during the optimization process.
Because two parameters could be adjusted, excellent agreement was achieved for the left branch, whereas the model did not have enough degrees of freedom to match the right branch, which is much harder to reproduce. 
This is also clear that for highly collisional process, wall processes have less effect on the breakdown. 
Further improvements could be achieved by using a more sophisticated SEE model, especially for low-energy electrons, which play the most important role here.
For example, the elastic yield is assumed to be independent of the incidence angle, which was shown to have some effect on the resulting yield~\citep{lofflerComprehensiveAnalysisElectron2023}.
Given the present experimental uncertainty, the SEE model was deemed sufficient to achieve reasonable agreement.

\section{2D PIC simulations}
\label{section_3_2d_pic}

\begin{figure}[!htb] 
	\centering
	\includegraphics{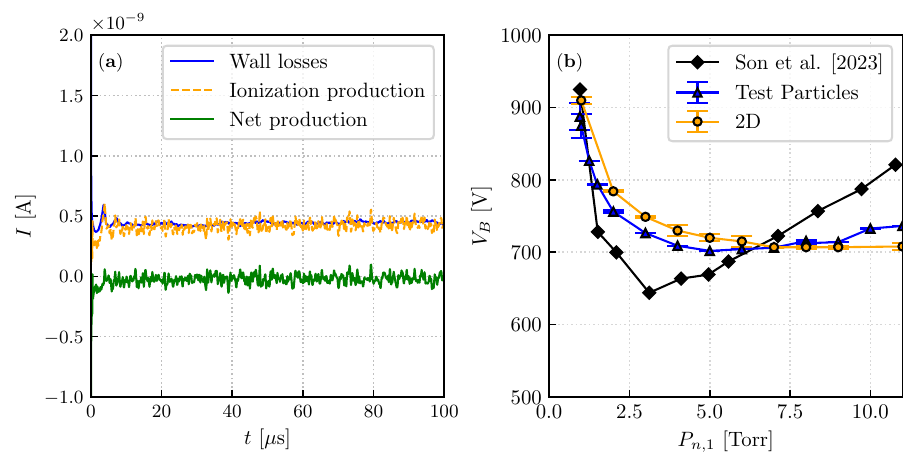}
	\caption{(a): Global particle balance for ions in the 2D PIC simulation with a top pressure $P_{n,1}=\SI{3}{\torr}$. (b): Comparison of breakdown voltages found with the full 2D PIC simulations against experimental results from Son \textit{et al.}~\cite{sonUnintendedGasBreakdowns2023} and the test particle simulations from \Cref{Fig_BO_optimize_3_points}.}
    \label{Fig_Paschen_2D}
\end{figure}

The SEE law found in \Cref{Table_SEE_params} following the procedure described in \Cref{subsec_calibration_process} was used in the 2D setup that models the experiment in \Cref{sec_1_subsec_1_experiment_main_assumption}.
For a given imposed cathode voltage, $|V_C|$, a particle balance was monitored in the computational domain.
The breakdown voltage is found when a steady state is achieved, i.e., ionization production is compensated by wall losses for several ion transit times, as shown in \Cref{Fig_Paschen_2D} (a).

Following this procedure, we compare the Paschen curve obtained from the full 2D setup with test particle simulations and the experimental measurements available in \Cref{Fig_Paschen_2D} (b).
We observe that the test particle simulations provide an excellent estimate of the breakdown voltage, justifying their use for faster and reliable simulations. 
The slight discrepancies can be attributed to geometric differences, the electrodes being on the side wall, and also to a local edge effect between the dielectric block and the cathode. 


\begin{figure}[!htb] 
	\centering
	\includegraphics{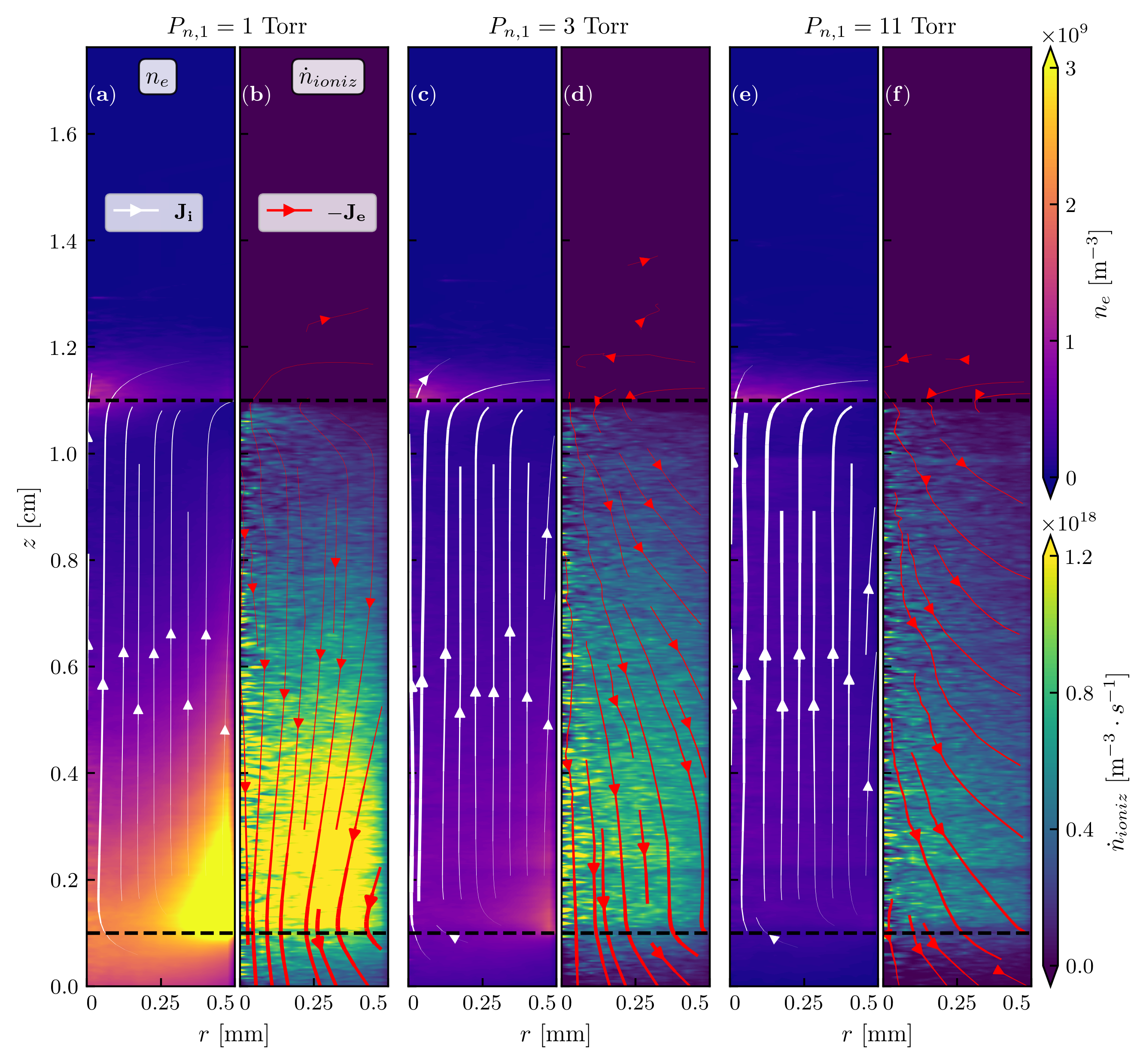}
	\caption{2D maps of electron density $n_e$ and ionization source term $\dot{n}_{ioniz}$ in the narrow gap for a top pressure $P_{n,1}=\SI{1}{\torr}$ (a-b), $P_{n,1}=\SI{3}{\torr}$ (c-d) and $P_{n,1}=\SI{11}{\torr}$ (e-f). Streamlines of the electric field $\vb{E}$ are also shown. The black dashed horizontal lines at $z=\SI{0.1}{\centi\meter}$ and $z=\SI{1.1}{\centi\meter}$ delimit the regions adjacent to the cathode (top), the dielectric block (middle), and the anode (bottom). Red streamlines show the opposite of electron flux $\mathbf{J_e}$, such that its direction is the same as the electron velocity. White streamlines denote the ion flux $\vb{J_i}$. The width of streamlines is proportional to the maximum magnitude in their respective panel.}
    \label{Fig_2D_maps_ne_ioniz}
\end{figure}

In \Cref{Fig_2D_maps_ne_ioniz}, the 2D maps of the electron density and the ionization source term are shown for the different points of the Paschen curve, representative and of its left and right branches, with $P_{n,1}=\SI{1}{\torr}$ and $P_{n,1}=\SI{11}{\torr}$, respectively, and the transition between them at $P_{n,1}=\SI{3}{\torr}$.
For all pressure points, the electric field is mostly axial in the dielectric region, except at the electrode-dielectric junctions located at $r=\SI{0.5}{\milli\meter}$ and $z=0.1-\SI{1}{\centi\meter}$, where edge effects become significant.
Following the electric field lines, the ions accelerate toward the cathode located on the top side wall.
From the ion streamlines we observe that a minor portion of them diffuse and are lost to the dielectric block before reaching the cathode, thus reducing (insignificantly) the efficiency of the breakdown mechanism.
Ion-induced secondary electron emission releases electrons that multiply with a maximum ionization source near the anode.
As shown in \Cref{Fig_2D_maps_ne_ioniz} (d-f), emitted electrons also diffuse toward the dielectric block, which is consistent with established theory~\citep{kolobovTransitionTownsendDischarge1994,lisovskiyDcBreakdownLow2011}.
When electrons hit the wall, secondary electrons may be emitted following the law whose parameters are given in \Cref{Table_SEE_params}.
From \Cref{Fig_2D_maps_ne_ioniz}, electron-induced SEE appears to be a significant effect for the left branch of the Paschen curve because near the anode electron trajectories originate from the wall and the electron density is higher close to the side wall.
In contrast, for the right branch of the Paschen, for which the neutral pressure is higher, the density and ionization profiles are more uniform radially, suggesting that the SEE effects are lower.
Those observations are consistent with \Cref{Fig_SEE_law_3_points}, from which we predicted that the total SEE yield could even exceed unity on the left branch of the Paschen curve.
When the SEE yield is high and significant, the electron density can locally peak near the wall, an effect which is not predicted by previous theory, which assumes only that wall effects are limited to electron radial diffusion~\citep{kolobovTransitionTownsendDischarge1994}.

\clearpage


\section{Conclusion}
\label{section_conclusion}

In this paper, we presented the modeling of the breakdown process in a narrow gap tube, based on a showerhead like geometry, similar to what can be found in the semiconductor manufacturing industry. 
This type of geometry is prone to undesired gas breakdown events. 
Modeling this system accurately required a detailed understanding of the electron-induced SEE.
Unfortunately, SEE yield data are scarce, difficult to measure, and sensitive to actual operating conditions.
Numerical simulations can be used to test whether established physics-based SEE laws can predict experimental data for voltage breakdown.
To efficiently estimate the unknown parameters of the SEE yield laws, we adopt a two-step strategy, outlined below.
First, the numerical simulations are accelerated by applying both computer science best practices and simplifying physics-based assumptions.
This allows us to perform hundreds of short test particle simulations within a few days, using few computational resources. 
Furthermore, we couple those conventional simulations to a Bayesian optimizer workflow that speeds up the search for SEE yield parameters. 
This search is bounded by imposing conditions on those parameters using reasonable physics constraints and available experimental data.
Using this method, we were able to estimate unknown SEE yield parameters of alumina accounting for elastically and inelastically backscattered electrons along with true secondary electron emissions as detailed in \Cref{Table_SEE_params}, the law being shown in \Cref{Fig_SEE_law_3_points}.

This work underlines the importance of the electron-induced SEE, which reduces the breakdown voltage when wall effects are important.
They contribute to the replenishment of the high-energy electron population lost to the wall, driving the ionization production.
When the mean electron energy is moderate, here below \SI{30}{\electronvolt}, the elastic reflection SEE yield is dominant, which corresponds to the conditions of the right branch of the Paschen curve in this work.
In contrast, when the mean electron energy is higher, true secondaries become preponderant and mostly affect the left branch of the Paschen curve. 
A high SEEY can substantially reduce the breakdown voltage relative to the case where SEE is neglected.

This work illustrates how readily measurable macroscopic quantities, here the breakdown voltage, can be used to infer material properties that are difficult to measure directly, such as the electron-induced secondary electron emission yield, especially at low incident energies.

\section{Acknowledgments}

This work was supported by the AI/ML program of the U.S. Department of Energy (DOE) Office of Fusion Energy Science (FES) through grant number DE-SC0024522. 
The simulations presented in this article were performed on computational resources managed and supported by Princeton Research Computing, a consortium of groups including the Princeton Institute for Computational Science and Engineering (PICSciE) and the Office of Information Technology’s High Performance Computing Center and Visualization Laboratory at Princeton University. 
This research used resources of the National Energy Research Scientific Computing Center (NERSC), a U.S. Department of Energy Office of Science User Facility located at Lawrence Berkeley National Laboratory, operated under Contract No. DE-AC02-05CH11231 using NERSC Award No. BESERCAP0032989.

%

\clearpage

\appendix

\section{Paschen curve with a planar geometry}
\label{appendix_planar}

\begin{figure}[!htb] 
	\centering
	\includegraphics{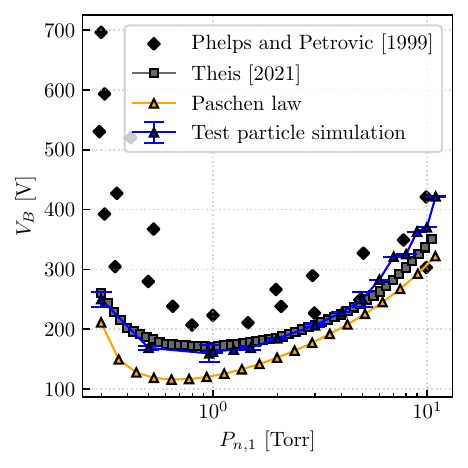}
	\caption{Comparison of Paschen curves for two planar electrodes separated by a gap $L=\SI{1}{\centi\meter}$ with a uniform neutral argon background gas.}
	\label{Fig_planar_check}
\end{figure}

Mini-PIC capability to conduct breakdown simulations has been tested for a planar configuration for which electrodes are separated by a gap $L=\SI{1}{\centi\meter}$ and the neutral pressure is uniform.
The predicted Paschen curve is given in \Cref{Fig_planar_check} and agrees well with previous particle simulations from Theis \textit{et al.}~\citep{theisComputingPaschenCurve2021}.
The theoritical Paschen law is given by \Cref{eq_paschen_law}

\begin{equation}
1=\gamma(\exp{(\alpha L)}-1),
\label{eq_paschen_law}
\end{equation}

\noindent where the first Townsend coefficient $\alpha$ for argon are taken from
Maric \textit{et al.}~\citep{maricParametrizationMixtureLaws2005}, whose
parametric formula is valid over a wider range of reduced electric fields
than simpler expressions~\citep{liebermanPrinciplesPlasmaDischarges2005}.
The ion-induced SEE yield is set to 0.07, which corresponds to a clean stainless steel cathode~\citep{phelpsColdcathodeDischargesBreakdown1999}.
Since the breakdown voltage is a weak function of the ion-induced SEE yield, multiple experimental breakdown voltages for different materials, compiled by Phelps \textit{et al.}~\citep{phelpsColdcathodeDischargesBreakdown1999}, can also be used as a point of comparison. 
Overall, the test particle simulations using Mini-PIC agree well with both theoretical and experimental Paschen curves.

\bibliography{central_bibtex_library_zotero_3}

\end{document}

%% file: customed_settings_pop.tex
\usepackage{graphicx}
\usepackage{dcolumn}
\usepackage{bm}

\usepackage[utf8]{inputenc}
\usepackage[T1]{fontenc}

\usepackage{mathptmx}
\newcommand{\cmtextItal}[1]{\textit{\text{\fontfamily{cmr}\selectfont #1}}}
\usepackage{etoolbox}
\usepackage{soul}

\usepackage{placeins} 

\usepackage[USenglish]{babel}
\usepackage{physics}
\usepackage{cleveref}

\usepackage[binary-units]{siunitx}
\DeclareSIUnit\gauss{G}
\DeclareSIUnit\townsend{Td}
\DeclareSIUnit\torr{Torr}
\usepackage{todonotes}

\usepackage{mathtools}

\usepackage{booktabs}
\newcolumntype{C}{>{$}c<{$}}
\newcolumntype{L}{>{$}l<{$}}
\newcolumntype{R}{>{$}r<{$}}
\newcommand{\ra}[1]{\renewcommand{\arraystretch}{#1}}

\newcommand{\refonlinecite}[1]{Ref.~[\onlinecite{#1}]}
\newcommand{\refsonlinecite}[1]{Refs.~[\onlinecite{#1}]}

